\documentclass[aps,twocolumn,floats,prl,nofootinbib]{revtex4}
\usepackage{graphics,graphicx,epsfig}
\usepackage{amssymb,color}
\usepackage{amsmath}
\usepackage{epsf,epstopdf,wrapfig}
		
\begin{document}

\title{More molecules, less information?}

\author{William Bialek$^a$ and Thomas Gregor$^{a,b}$}
\affiliation{$^a$Joseph Henry Laboratories of Physics and Lewis--Sigler Institute for Integrative Genomics, Princeton University, Princeton NJ 08544 USA}
\affiliation{$^b$Department of Developmental and Stem Cell Biology UMR3738, Institut Pasteur, 75015 Paris, France}

\date{\today}
\begin{abstract}
Information flow through biochemical and genetic networks is limited by the small numbers of molecules involved.   Extracting the maximum possible information from these few molecules requires ``matching'' between the distribution of inputs and the behavior of the network itself.  If cells achieve the optimal match under natural conditions, artificially increasing the number of molecules at the input can decrease information transmission even though the system should be less noisy.  Calculations in a simple model suggest that this counterintuitive effect is small but observable. 
\end{abstract}

\maketitle

Throughout the living world, information is represented by the concentrations of specific molecules \cite{ptashne_1986,gerhart+kirschner_1997,ptashne+gann_2002,alberts+al_2002}.  Perhaps surprisingly, these concentrations can be quite small even when the information being represented is crucial for survival.  As an example, the transcription factor proteins that bind to DNA and regulate the reading out of genetic information act at concentrations of $\sim 10\,{\rm molecules}/\mu{\rm m}^3$ and sometimes even less, so we expect that signals carried by these molecules will be noisy.  This suggests that evolution may select for mechanisms that squeeze as much information as possible out of these limited numbers of molecules, and this optimization principle has been explored widely \cite{bialek_24}. The idea of maximizing information with limited resources has a longer history in the context of neural coding, where the hypothesis of ``efficient representation'' arose not long after the formulation of information theory itself \cite{mackay+mcculloch_52,attneave_54,barlow_59}.

While the principle of maximizing information has led to many new experiments in neural coding, it is difficult to manipulate the patterns of neural activity in ways that could test the principle more directly and quantitatively.  Molecular scale systems, however, offer more direct experimental control.  If the relevant molecules are proteins, as with transcription factors, they are encoded in the genome.  In many cases each cell has two copies of these genes, one from each parent, and we can manipulate the system to delete one copy or add extras.  To a first approximation, protein abundance should scale with gene copy number.  Experiments of this type were crucial in identifying a protein Bicoid (Bcd) that provides input to a network of interacting genes controlling the early stages of development in the fruit fly embryo \cite{driever_88a,driever_88b}.  

The concentration of Bcd varies along the length of the embryo, allowing concentration to convey information about position.  Individual cells, in different positions, thus experience concentrations drawn out of a distribution $P_0(c)$ that has been measured accurately and is highly reproducible from embryo to embryo.  Changing the number of {\em bcd} gene copies should shift the distribution $P_0(c) \rightarrow (1/\lambda) P_0(c/\lambda)$; this shift has been verified, quantitatively, and more complicated forms of genetic engineering allow a nearly continuous control of the scaling factor $0.5 < \lambda < 2.5$ \cite{liu+al_2013}.  To be clear, $\lambda =1$ is the wild type embryo with two copies of the {\em bcd} gene, $\lambda =0.5$ is a reduction to one copy, and $\lambda >1$ is reached by adding copies.  This ability to manipulate the distribution of inputs opens  a novel path to testing ideas about the optimization of information flow.

There are many steps in the optimization of information transmission in a genetic network \cite{bialek_24}.  Cells can make more or less efficient use of the information encoded in the network output, and there is a notion of optimal readout \cite{petkova+al_2019}.  The internal architecture and parameters of the network influence the information flow: responses can be distributed to make better use of the available dynamic range \cite{tkacik+al_2009}, repressive interactions among genes can remove redundancy \cite{walczak+al_2010},  positive feedback loops can generate longer time scales to average out noise \cite{tkacik+al_2012}, and more \cite{sokolowski+tkacik_2015,sokolowski+al_2016}. Finally, given the signals and noise in the network, the distribution of inputs can be shaped to make maximal use of the most reliable signals while maintaining a larger dynamic range \cite{tkacik+al_2008a,tkacik+al_2008b,dubuis+al_2013b}.  There is evidence for all of these effects in the fly embryo, and the same principles are relevant to the optimization of information transmission in neural systems and signaling networks more generally \cite{bialek_24,bruckner+tkacik_2024, tkacik+tenwolde_2025,barton+tkacik_2026}. 

If we manipulate the system so that $P_0(c) \rightarrow (1/2) P_0(c/2)$ then all concentrations are doubled and naively the noise levels in the system will be reduced.  But if the distribution $P_0(c)$ is matched to the signal and noise characteristics of the network, then  such perturbations can reduce the total information flow even if some particular signals are transmitted with higher fidelity.  We make this intuition precise using a combination of general arguments and simplified models

Rather than thinking about a full network, let's consider that the input molecule controls the expression level of a single gene; we work in steady state.  The input concentration is $c$, as above, and the output concentration will be denoted by $g$.  There is some mean response $\bar g (c)$, and there are fluctuations around this mean. For simplicity let us consider that the noise is Gaussian, so the distribution of expression levels given the input is
\begin{equation}
P(g|c) = {1\over\sqrt{2\pi\sigma_g^2(c)}}\exp\left[ - {{(g - \bar g(c))^2}\over{2\sigma_g^2 (c)}}\right] .
\label{gbar_def}
\end{equation}
The average (or mutual) information that the output conveys about the input is
\begin{equation}
I(c;g) = \int dc\int dg\, P(g|c) P(c)\log_2 \left[ {{P(g|c)}\over{P_g(g)}}\right],
\end{equation}
where as usual the marginal distribution of outputs is
\begin{equation}
P_g(g)  = \int dc\, P(g|c) P(c) ;
\end{equation}
here and in what follows information is measured in bits, hence $\log_2$.
Importantly we can rewrite this as 
\begin{equation}
I(c;g) = \int dc\int dg\, P(g|c) P(c)\log_2\left[ {{P(c|g)}\over{P(c)}}\right], 
\end{equation}
where $P(c|g)$ is the distribution of inputs given the output; this distribution embodies the inferences we (or the organism) can draw about the input when having access only to the output.

If the noise level is small then it is plausible that $P(c|g)$ is Gaussian with a variance that we can estimate just by propagating errors
\begin{equation}
\sigma_c  = {\bigg |} {{d\bar g (c)}\over {dc}}{\bigg |}^{-1}\sigma_g .
\end{equation}
Further, when the noise is small we can exchange averages over outputs for averages over inputs, using
\begin{equation}
P_g(g) dg \approx P(c)dc{\bigg |}_{c: \bar g (c) = g} .
\end{equation}
This gives
\begin{equation}
I(c;g) =  -  \int dc\, P(c)\log_2\left[ \sqrt{2\pi e} P(c)  \sigma_c(c)\right] .
\end{equation}
In this low noise limit, the distribution of inputs that maximizes the information is \cite{tkacik+al_2008a,tkacik+al_2008b}
\begin{eqnarray}
P_{\rm opt} (c) &=& {1\over Z} {1\over {\sigma_c (c)}}\label{match1}\\
Z &=& \int {{dc}\over{\sigma_c (c)}}
\end{eqnarray}
We can substitute to give the information with an arbitrary distribution
\begin{eqnarray}
I(c;g) &=&  \int dc\, P(c)\log_2\left[ {Z\over\sqrt{2\pi e}} {{P_{\rm opt}(c)}\over {P(c)}}   \right] \\
&=& \log_2\left[ {Z\over\sqrt{2\pi e}} \right] - D_{KL} \left[ P(c)|| P_{\rm opt}(c)  \right],
\label{DKL_loss}
\end{eqnarray}
where $D_{KL}$ is the Kullback--Leibler divergence.  

We note that $D_{KL}$ is positive (semi--)definite, so {\em any} change in the distribution away from $P_{\rm opt}(c)$ causes a loss of information.  Combining the results above we have
\begin{equation}
P_{\rm opt} (c) \propto {1\over{\sigma_g(c)}} {\bigg |} {{d\bar g (c)}\over{dc}} {\bigg |},
\end{equation}
which depends only on the underlying regulatory mechanisms and not on the actual inputs.  By shifting the distribution $P(c)$ toward larger concentrations we expect that the system can sample conditions under which $\sigma_c$ or $\sigma_c / c$ is smaller, but the total information flow is a balance between the range of signals and the noise level associated with particular signals.  Thus we can have more molecules and less information.

This general argument requires one important qualification.  In many systems, including the case of Bcd, it seems that there is a well defined maximum concentration, so that $P(c > c_{\rm max}) = 0$.  If this is a hard constraint then the optimal distribution depends on the maximal concentration as well as on the structure of the noise:
\begin{eqnarray}
P_{\rm opt}(c; c_{\rm max}) &=& {1\over {Z(c_{\rm max})}}{1\over {\sigma_c (c)}} \Theta(c_{\rm max} - c)\\
Z(c_{\rm max}) &=&  \int_0^{c_{\rm max}}  {{dc}\over{\sigma_c (c)}} .
\end{eqnarray}
If we imagine that the system has found the optimum for the ``normal'' value of $c_{\rm max}$ and we scale the concentrations by a factor $\lambda$:
\begin{eqnarray}
P(c) &\rightarrow& P_\lambda(c) = {1\over \lambda} P_{\rm opt}(c/\lambda ; c_{\rm max}) \\
I(c;g ) \rightarrow I(\lambda ) &=& \log_2\left[ { {Z(\lambda c_{\rm max})} \over \sqrt{2\pi e} } \right] \nonumber\\
&&\, - D_{KL} \left[ P_\lambda(c)|| P_{\rm opt}(c; \lambda c_{\rm max})  \right] .
\label{I_lambda}
\end{eqnarray}

The first term in the information $I(\lambda )$ is the maximum information that can be transmitted when the maximum input concentration is $\lambda c_{\rm max}$, and this increases monotonically with $\lambda$:  with more molecules it is {\em possible} to transmit more information. The second term is the reduction in information that comes from the mismatch between the distribution we obtain by scaling the concentrations and the optimal distribution appropriate to the larger maximal concentration.  Thus information transmission reflects a competition between reduced molecular noise and increased mismatch.

These general arguments are enough to tell us what we should look for experimentally:  change the number of copies of the relevant gene, scaling the distribution of concentrations, and see if we can detect the loss of information associated with departure from the optimized match.   To make our expectations more concrete it is useful to work through a simple example.  As before we will consider one input signal with concentration $c$ and one output at concentration $g$.  The optimization we are interested in is a {\em matching} between the input distribution $P(c)$ and the structure of signals and noise embodied in $\bar g(c)$ and $\sigma_g(c)$.  We can look at the matching condition from either side, and indeed the first application of these ideas to neural coding took the distribution of inputs as given and sought the optimal input/output relation \cite{laughlin_1981}.  This is the path we take here.

\begin{figure}[t]
\centerline{\includegraphics[width = \linewidth]{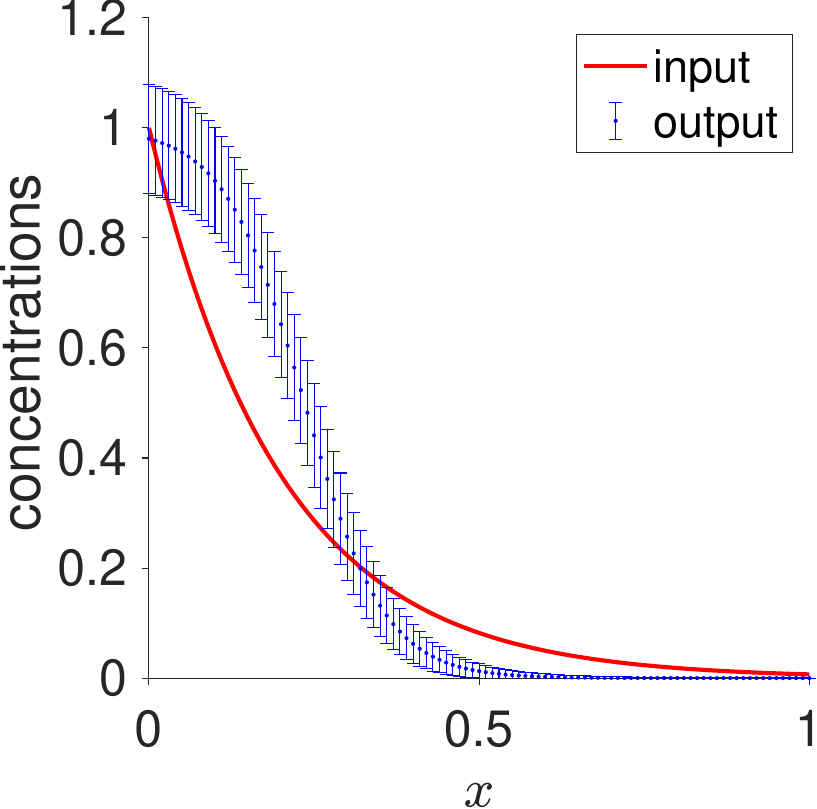}}
\caption{Input transcription factor concentration and output gene expression level in a simple model.  Input concentration (red) is a deterministic function of position $x$, $c(x) = C_0 e^{-x/\ell}$, with $C_0 = 1$ and $\ell = 0.2$. Outputs (blue) are shown as the mean $\bar g$ from Eq.~(\ref{hill}) with an error equal to the standard deviation $\sigma_g$ from Eq.~(\ref{sigmag_def}).  Parameters are $A=0.2$, $N_{\rm max} = 100$, $K=0.31$, and $h = 3.3$.
\label{io_fig}}
\end{figure}

By analogy with Bcd we imagine an input transcription factor whose concentration varies exponentially with position along the length of the embryo \cite{driever_88a,houchmandzadeh+al_2002,gregor+al_2007a}
\begin{equation}
c(x) = C_0 e^{-x/\ell},
\label{Cx}
\end{equation}
where position is normalized so that $0 < x < 1$.  This transcription factor controls the expression of a gene, and the mean expression level depends on the input concentration through a Hill function,
\begin{equation}
\bar g (c) = {{c^h}\over{c^h + K^h}} .
\label{hill}
\end{equation}
The constant $K$ sets the concentration scale at which activation occurs, the exponent $h$ measures the steepness or the effective degree of cooperativity in this activation, and we choose units such that the maximum mean expression level is $\bar g = 1$. 
An example of the input and output in this model is shown in Fig.~\ref{io_fig}. 

In order to describe information transmission we need to go beyond the mean responses and describe the noise in the system, as with the variance $\sigma_g^2 (c)$ above.   There can be many contributions to the variance of expression levels, but two of these cannot be eliminated by adjusting parameters \cite{tkacik+al_2009,tkacik+al_2008c}.  First, because the expression level reflects the synthesis and degradation of molecules through discrete kinetic steps, and these steps are individually stochastic, there must be a term $\sigma_g^2 \propto \bar g$.  Second, because the transcription factor molecules arrive at their targets by a random process, there must be an effective concentration noise $\langle (\delta c )^2\rangle \propto c$ \cite{berg+purcell_1977,bialek+setayeshgar_2005,note1,kaizu+al_2014}.  Putting these terms together we can write
\begin{equation}
\sigma_g^2 (c) = {1\over {N_{\rm max}}} \left[ \bar g(c) +  A c \left( {{d\bar g(c)}\over{dc}}\right)^2 \right] ,
\label{sigmag_def}
\end{equation}
where $N_{\rm max}$ is the maximum number of independent molecular events that contribute to full expression (e.g., mRNA molecules), and $A$ sets the scale of the effective concentration noise.  The error bars in Fig.~\ref{io_fig} show $\sigma_g(c)$.

\begin{figure}[t]
\centerline{\includegraphics[width = \linewidth]{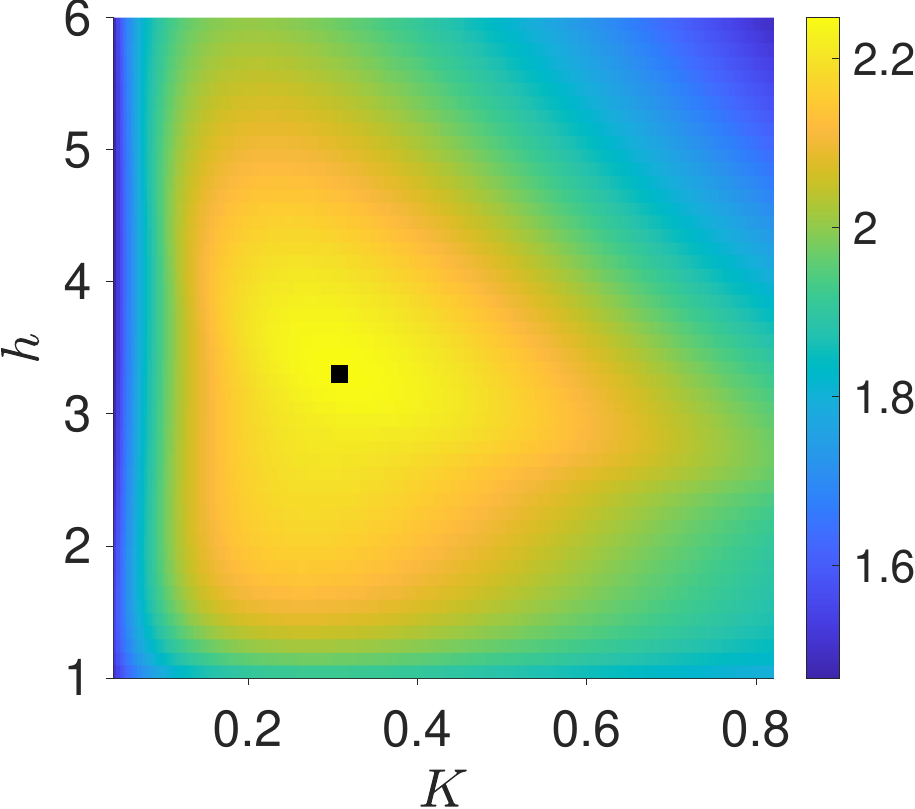}}
\caption{Optimizing the positional information $I(g;x)$ (in bits). Inputs are described by $C_0 = 1$ and $\ell = 0.2$ from Eq.~(\ref{Cx}),  the different contributions to the noise are set by $N_{\rm max} = 100$ and $A=0.2$ from Eq.~(\ref{sigmag_def}), and the parameters $K$ and $h$ in the response function are from Eq.~(\ref{hill}).  The optimum (black square) is at $K=0.31$,  $h = 3.3$, which are the parameters used in Fig.~\ref{io_fig}. \label{IKh_fig}}
\end{figure}

In the discussion above we have focused on the information that the output $g$ provides about the input $c$.  In the embryo it is more relevant to ask how much information is available about the position $x$.  Since the inputs are deterministic we have $P(g|x) = P(g|c(x))$, and we assume that cells are distributed uniformly along the length of the embryo, which we can take to be of unit length as in Fig.~\ref{io_fig}.  Then
\begin{eqnarray}
I(g;x) &=& \int_0^1 dx\,\int dg \,P(g|x) \log_2\left[ {{P(g|x)}\over{P_g(g)}}\right]  \\
P_g(g) &=& \int_0^1dx\, P(g|x) .
\end{eqnarray}
With the parameters in Fig.~\ref{io_fig} we find $I(g;x) = 2.25\,{\rm bits}$, which is close to the positional information carried by the expression of the gap gene {\em hunchback} \cite{dubuis+al_2013b,petkova+al_2019}.  In fact  the input/output parameters $K$ and $h$ used in Fig.~\ref{io_fig} were chosen to maximize this information, as shown in Fig.~\ref{IKh_fig}.

\begin{figure}[b]
\centerline{\includegraphics[width = \linewidth]{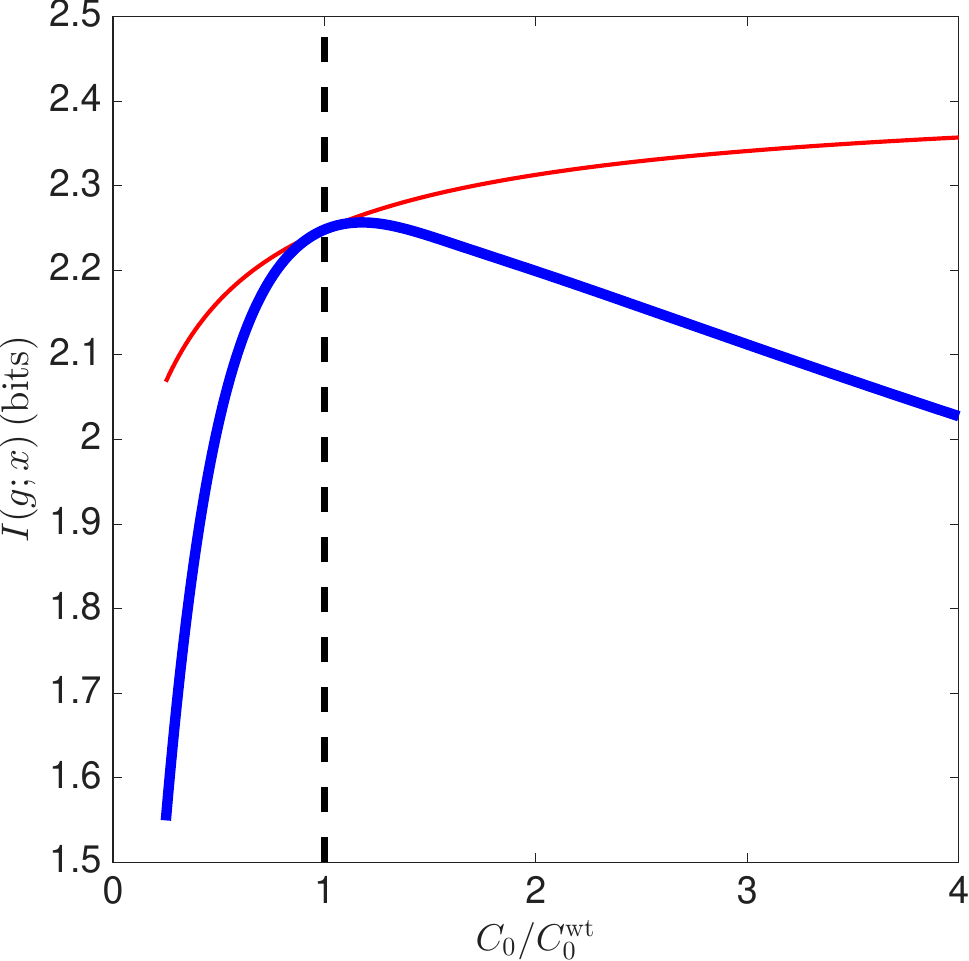}}
\caption{Positional information vs overall input concentration. In blue, the input/output parameters $K$ and $h$ are fixed at the values in Fig \ref{io_fig}, which optimize information transmission for $C_0 = C_0^{\rm wt} = 1$. In red, these parameters are re--optimized at each $C_0$. \label{IC0}}
\end{figure}

Now imagine that we manipulate the overall concentration of the inputs.  If we modify the number of copies of the relevant gene, as described above, then  we vary $C_0$ relative to the ``wild type'' $C_0 = 1$ while holding all other parameters fixed.  If we reduce the concentration we expect that everything will be noisier, reducing the information.  More subtly, the (optimized) parameters in Fig.~\ref{io_fig} are such that the maximal input concentration is just barely enough to saturate the output response, so if we reduce the input concentration the system won't be able to use its full dynamic range. In Figure~\ref{IC0} we show the positional information $I(g;x)$ as a function of the overall input concentration $C_0$, with other parameters fixed (in blue).  Indeed we see that lower concentrations result in less information, as expected.  More surprisingly, increasing $C_0$ produces a slight initial gain in information, followed by a gradual decline.  This arises because the optimization of parameters serves to match the distribution of inputs to the dynamic range and noise level of the input/output response.  Increasing $C_0$ breaks this matching condition, and eventually results in a loss of information.  While the exact magnitude of this loss depends on the details of the underlying network, the principle is general, as we saw already in Eq.~(\ref{DKL_loss}).

Although we see a loss of information as concentrations are increased, we still have the intuition that signals should be less noisy at higher concentrations.  To recover this result we re--optimize the parameters $K$ and $h$ for each value of $C_0$, giving us the red curve in Fig.~\ref{IC0}.  The different curves of course agree at $C_0 = 1$, and the fully optimized result always is above the result with fixed parameters.  In agreement with intuition, it is {\em possible} to transmit more information at higher concentrations, but this requires tuning the underlying parameters to different values.  But if we manipulate $C_0$ experimentally it seems unlikely that the system has a mechanism to adapt $K$ and $h$ to this change, at least on short time scales.

Although motivated by Bicoid and Hunchback in the fly embryo, our model is not intended as a quantitative description of this particular system.
Our goal here is not a detailed model for some particular system, but the more general prediction that when a system is optimized the information transmission can go down when the concentration of an input molecular species is increased.   Figure~\ref{IC0} is meant to show that this is not just an abstract conclusion, but potentially detectable in experimentally accessible concentration ranges.  Ideally the effect should be detectable without reference to any detailed model.

The neural code can adapt to the distribution of inputs very quickly, which means that there is only a brief transient period in which one can observe a decrease in information transmission following a shift in the distribution of inputs \cite{fairhall+al_2001}.  In a genetic network we expect that similar forms of adaptation could occur on evolutionary time scales, but not immediately \cite{li+al_2024,barton+tkacik_2026}.  On the other hand, the changes in information that result from changing the scale of input concentrations are perhaps surprisingly small, $\sim 10\%$ even when the scale ranges from $C_0 = 0.5 - 2.5$.  But with large data sets \cite{nikolic+al_2024} and better estimators \cite{tkacik_pcom} these small changes can be measured reliably.  A direct demonstration that increasing the concentration of input signals  reduces information flow through a genetic network would provide strong evidence that the natural parameters of the network are optimized.

We thank G Tka\v{c}ik for many discussions about these problems.  This work was supported in part by the US National Science Foundation through Grant PHY--2514941;   by the
European Research Council (ERC-2023-SyG,  101118866); and by the US National Institutes of Health through Grants  
R01GM097275 and R01HD123331.

\end{document}